\documentclass[letterpaper]{article} 
\usepackage[preprint]{aaai2027}  
\usepackage[hyphens]{url}  
\usepackage{graphicx} 
\usepackage{natbib}  
\usepackage{caption} 
\usepackage{algorithm}
\usepackage{algorithmic}
\usepackage{amsmath}
\usepackage{amssymb}
\usepackage{booktabs}

\newtheorem{proposition}{Proposition}

\newcommand{\Vm}{\mathcal{V}}
\newcommand{\Tm}{\mathcal{T}}
\newcommand{\Uv}{U^{\Vm}}
\newcommand{\Ut}{U^{\Tm}}
\newcommand{\Mv}{M^{\Vm}}
\newcommand{\Mt}{M^{\Tm}}
\newcommand{\gmass}{g_{\mathrm{mass}}}
\newcommand{\gcont}{g_{\mathrm{cont}}}
\newcommand{\ours}{CLoSS}
\newcommand{\best}[1]{\textbf{#1}}
\newcommand{\ci}[2]{{\scriptsize[#1,\,#2]}}

\title{Rebalance to Retrieve: Closed-Loop Semantic Supplementation \\ for Image--Text Matching}

\author{
Guangyuan Dong, Xuanbo Su\textsuperscript{\ensuremath{\dagger}}, Yufei Luo, Haodong Jing, Jiaye Lin,\\
Yuchao Hou, Rongchao Zhang, Jiaxin Liu, Jiayu Fang, Yangchen Zeng,\\
Xiaojian Lin, Shuang Chen, Zhen Tian\textsuperscript{*}, Jiachen Luo\textsuperscript{*}
}
\affiliations{
guangyuand@acm.org\quad jiachenluo699@gmail.com\\
\textsuperscript{\ensuremath{\dagger}}Equal contribution with the first author.\quad
\textsuperscript{*}Corresponding authors.
}

\begin{document}
\maketitle

\begin{abstract}
Image--text matching compares two representations tacitly assumed to describe the
same content at comparable granularity. They usually do not: a caption names a
handful of concepts while its image affords many more, or the reverse. We
formalise this as \emph{semantic coverage imbalance} and make it measurable. Our
Coverage--Balance Estimator projects both modalities onto one shared dictionary of
dynamic semantic atoms and combines a mass gap with a content gap. We
instantiate the balance estimator using a lever-inspired formulation in which
own-side salience supplies the arm and cross-modal support supplies the force,
yielding a statistic that is provably symmetric, approximately scale-invariant, \emph{exactly}
invariant to token duplication, and equal to one only when the two coverage
profiles coincide, a property that scalar capacity gaps lack. We then close the
loop: a bounded guarded controller supplements the deficient modality from a
train-only evidence bank, with proofs of finite termination, monotone descent,
coverage-cap feasibility, mass conservation and candidate independence, so
supplementation remains candidate-independent and preserves single-pass
encoding. Blind human annotation validates the estimator (three-way macro-F1
$0.72$ vs $0.61$ for the strongest learned alternative). \ours{} improves rSum by
$6.2/6.1/8.7$ on Flickr30K/MSCOCO-1K/MSCOCO-5K over a re-trained
matched D2S-VSE baseline, consistent across all five seeds, adds
$3.7$ points on SugarCrepe, and by design leaves balanced pairs untouched.
\end{abstract}

\section{Introduction}

Two-tower image--text matching rests on an assumption that is rarely stated and
almost never checked: that the two embeddings being compared summarise \emph{the
same semantic content}. A caption such as ``a dog in grass'' names a few
concepts, while its image may also show the frisbee in the dog's mouth, a nearby
person, and the fence behind them. The converse is equally common: captions
assert relations, counts and attributes that no single region supports.

We call this \emph{semantic coverage imbalance}. It is neither modality gap, since
both embeddings may be perfectly calibrated and still describe different things,
nor annotation noise, since neither side is wrong. It is a mismatch in \emph{what
is covered}, and its effect on retrieval is systematic rather than random: the
side that covers less semantic ground caps the score of the correct pair, while a
distractor that happens to match the impoverished side is rewarded.

\begin{figure}[t]
\centering
\includegraphics[width=\columnwidth]{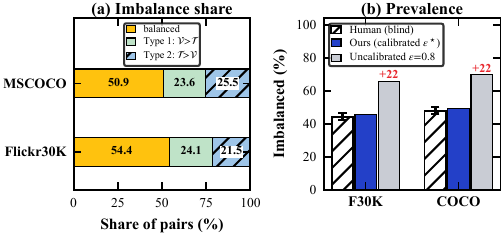}
\caption{Coverage imbalance is prevalent under a human-calibrated threshold.
(a) Share of pairs that are balanced or imbalanced in each direction under the
human-calibrated $\epsilon^\star$. (b) Our estimator tracks blind human
prevalence within $1.4$ points, whereas an uncalibrated $\epsilon\!=\!0.8$
over-reports it by ${>}21$ points.}
\label{fig:prevalence}
\end{figure}

Prior work has asserted the prevalence of this condition using thresholds on its
own model's statistics, which is circular. We instead collected blind human
judgements of which side of a pair is semantically richer, calibrated one
threshold on those labels, and only then measured prevalence.
Figure~\ref{fig:prevalence} reports $45.6\%$ of Flickr30K and $49.1\%$ of MSCOCO
pairs imbalanced, closely tracking the human rates ($44.2\%$, $47.9\%$), whereas
an uncalibrated threshold over-reports prevalence by more than twenty points.

Existing responses keep the representations fixed and make the \emph{comparison}
smarter, through cross-attention over regions and words
\citep{scan2018,imram2020,chan2023}, relation-aware aggregation
\citep{vsrn2019,hrem2023,cora2024}, or sharper pooling \citep{gpo2021}. None can
manufacture evidence one side never encoded, and the strongest pay for precision
with pairwise scoring that does not scale. A second line closes the gap by
distillation \citep{d2svse2025,ascl2024,acfr2025} or balance-aware reasoning
\citep{cibrn2023}, but still measures imbalance with an unvalidated scalar and
supplements in an open loop.

Our position is that the representation should be \emph{completed before it is
compared}, and that the completion must be a controlled process with stated
guarantees. Archimedes, explaining how he found the area of a parabolic segment,
drew exactly this distinction:

\begin{quote}\small\itshape
``Certain things first became clear to me by a mechanical method, although they
had to be demonstrated by geometry afterwards.''
\hfill---\upshape Archimedes, \emph{The Method} \citep{heath1912method}
\end{quote}

\noindent
We follow that order. The mechanical picture is a lever: two coverage profiles
hang on a beam and imbalance is a net torque. We instantiate the balance
estimator using a lever-inspired formulation, then discharge every claim it
suggests with a proof or a controlled experiment.

\paragraph{Contributions.}
\textbf{(1)} The Coverage--Balance Estimator (CBE) scores a pair on one shared
dictionary, combining a mass gap with a content gap;
Proposition~\ref{prop:cbe} gives symmetry, approximate scale invariance, \emph{exact}
duplication invariance, a bounded range, and the identity
$B=1\!\iff\!\Uv\!=\!\Ut$. Blind human annotation confirms it measures what we
claim (\S\ref{sec:construct}).
\textbf{(2)} \ours{} rebalances by bounded guarded control
(Alg.~\ref{alg:bgc}). Propositions~\ref{prop:bgc}--\ref{prop:cons} give finite
termination with an explicit exit state, monotone descent of a bounded
potential, coverage-cap feasibility, single consumption of evidence, and exact
conservation between accounted and written mass.
\textbf{(3)} Evidence comes from a \emph{train-only} bank, so the controller never
reads the candidate it is scored against. Proposition~\ref{prop:indep} yields
independence of irrelevant alternatives and single-pass cacheable galleries;
empirically hard-negative similarity moves by $+0.014$ against $+0.061$ for
positives, while pair-conditioned fusion inflates both alike.
\textbf{(4)} A validation programme that ties every claim to a dedicated
experiment: blind human annotation, six equal-budget mechanism controls,
controlled semantic interventions, a $30$K-pair study of controller behaviour,
and paired significance tests over five seeds.

\section{Related Work}

\paragraph{Fine-grained alignment.}
Region--word alignment \citep{scan2018,imram2020,sgraf2021,naaf2022}, hard
assignment \citep{chan2023} and patch pruning \citep{laps2024} select existing
evidence. PBSL targets text-based person retrieval \citep{shen2023pbsl};
TLV-CoRe aligns tactile, language and vision through collaborative learning
\citep{zhou2026tlvcore}.

\paragraph{Coverage and calibration.}
Caption distillation \citep{d2svse2025}, asymmetric objectives
\citep{ascl2024,acfr2025} and information balance \citep{cibrn2023} address
related retrieval concerns. SPARC calibrates incomplete queries
\citep{mao2026sparc}; $A_3B_2$ adapts vision--language branches asymmetrically
\citep{zhou2026a3b2}. \ours{} measures coverage gaps and guards potential descent.

\paragraph{Evidence and composition.}
Dictionaries \citep{pan2021,plga2022} and memory \citep{member2021,imeb2024,raclip2023}
enrich representations. PriMD retrieves primitives for missing-modality emotion
recognition \citep{primd2026}; PRAM connects modalities through partwise pivot
statistics \citep{chen2026pram}; SAVERA reuses visual evidence for captioning
and VQA \citep{shen2026savera}. Our train-only bank supports candidate-independent
updates (Proposition~\ref{prop:indep}). Denoising repairs correspondence
\citep{cream2024,l2rm2024,asl2025}; compositionality tests probe relations
\citep{aro2023,winoground2022,sugarcrepe2023}. IMAGPose and IMAGDressing-v1
condition generation on pose, garment and text cues
\citep{shen2024imagpose,shen2025imagdressing}. CERES, LANCE and LEDGER
refine generation through re-indexing, language verification and coverage
\citep{ledger2026,ceres2026,lance2026}.

\paragraph{Resource-aware computation.}
InherNet compresses pretrained networks, including image--text retrieval
encoders \citep{zhou2026inhernet}; CoLA coordinates low-rank adaptation
\citep{zhou2025cola}; PureKV compresses multimodal caches with spatial--temporal
sparse attention \citep{jiang2025purekv}.
Other efficiency methods adapt language models
\citep{liu2025rora,liu2025toward}, configure segmentation
\citep{liu2023scalable,liu2024tsla}, distil agents or route context
\citep{liu2026structured,liu-etal-2026-rcr}, and budget embodied reasoning
\citep{liu2026should}. World-action-model audits assess speedups and evaluation
integrity \citep{liu2026does}. \ours{} budgets semantic supplementation.

\begin{figure}[t]
\centering
\includegraphics[width=0.90\columnwidth]{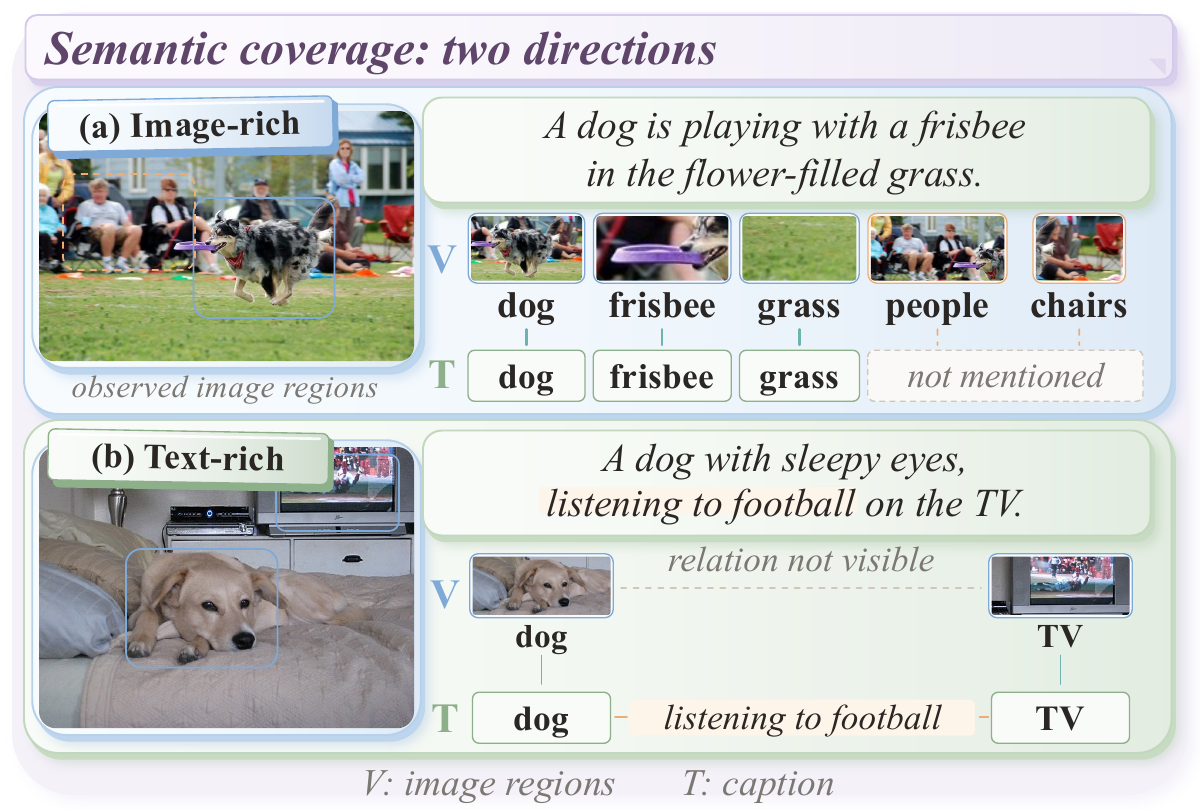}
\caption{Coverage imbalance in both directions: (a) image concepts absent from the caption; (b) caption details unsupported by image regions. Shared atoms expose the missing concepts.}
\label{fig:types}
\end{figure}

\begin{samepage}
\section{Measuring Coverage Imbalance}
\label{sec:measure}

\begin{quote}\small\itshape
``Equal weights at unequal distances are not in equilibrium, but incline towards
the weight which is at the greater distance.''
\hfill---\upshape \emph{On the Equilibrium of Planes}, Post.~I
\end{quote}
\end{samepage}

\subsection{Coverage on a shared dictionary}

An image yields region features $\{v_p\}$ and a caption token features
$\{w_q\}$, both projected into a joint space. The two sides are made comparable
by \emph{one} dictionary $R=\{r_1,\dots,r_N\}$ of dynamic semantic atoms shared
by both modalities, so index $i$ denotes the same concept for images and for
text. For modality $\phi\!\in\!\{\Vm,\Tm\}$ with elements $\{e_\ell\}$,
let $\widetilde\mu^\phi_{\ell,i}$ be the softmax over cosine similarities to
atoms at temperature $T_\mu=0.07$. Retain the indices
$K_\ell=\{i:\widetilde\mu^\phi_{\ell,i}\ge\tau_f\}
\cup\{\arg\max_i\widetilde\mu^\phi_{\ell,i}\}$, with threshold $\tau_f=0.10$.
The filtered soft assignment (membership) is
\begin{equation}
\mu^{\phi}_{\ell,i}\propto
\exp\!\big(\langle \hat{e}_\ell,\hat{r}_i\rangle/T_\mu\big)\,
\mathbb{1}[i\in K_\ell],
\label{eq:member}
\end{equation}
renormalised over $i$. Hats denote $\ell_2$ normalisation (zero stays zero);
the top-$1$ fallback prevents thresholding from deleting an element. The
\emph{coverage profile} is
\begin{equation}
U^{\phi}_i=\max_{\ell}\ \mu^{\phi}_{\ell,i}\in[0,1].
\label{eq:cov}
\end{equation}
Max-pooling measures whether concept $i$ is present; summation also counts
repetition. Equation~\eqref{eq:cov} is exactly duplication-invariant
(Prop.~\ref{prop:cbe}(iii)): duplicating words moves our statistic by
$\le0.003$, while genuine deletions move it by up to $0.33$
(Fig.~\ref{fig:construct}b).

\subsection{A lever-inspired balance estimator}

Let $A\in\mathbb{R}^{N\times N}$ be the atom co-occurrence operator,
estimated from training-split counts, which are symmetrised, smoothed and then
row-normalised; the resulting $A$ need not be symmetric. Following
Postulate~I we give each concept a position and a weight:
\begin{align}
x^{\phi}_i &= U^{\phi}_i\Big/\textstyle\sum_k U^{\phi}_k
  &&\text{arm: own-side salience}\label{eq:arm}\\
c^{\phi}_i &= \textstyle\sum_j A_{ij}\,U^{\psi}_j
  &&\text{force: cross-modal support}\label{eq:force}\\
M^{\phi}   &= \textstyle\sum_i c^{\phi}_i x^{\phi}_i
             = \mathbb{E}_{i\sim x^{\phi}}\big[c^{\phi}_i\big]
  &&\text{torque}\label{eq:torque}
\end{align}
with $\psi$ the opposite modality. Torque is the salience-weighted support
$\psi$ provides to $\phi$'s concepts. The arm uses the own side and the force
the other, avoiding deterministic transforms of one modality's aggregate.
This concerns \emph{parameterisation}, not statistical independence: distance
correlation is $0.14$, versus $0.96$ for a same-source variant, which loses
$2.44$ points (\S\ref{sec:mech}).

Imbalance has two faces and a single ratio captures only one, since two pairs can
have $\Mv\!=\!\Mt$ while covering disjoint concepts. We therefore combine
\begin{equation}
\gmass=\frac{|\Mv-\Mt|}{\Mv+\Mt+\delta},\;
\gcont=\frac{\|\Uv-\Ut\|_1}{\|\Uv\|_1+\|\Ut\|_1+\delta},
\label{eq:gaps}
\end{equation}
where $\delta=10^{-6}$ stabilises denominators, and $\gcont$ is the Bray--Curtis dissimilarity \citep{braycurtis1957} of the
coverage profiles, and define the \emph{Coverage--Balance Estimator}
\begin{equation}
B(I,T)=\exp\!\big(-(\gmass+\eta\,\gcont)\big)\in\big[e^{-(1+\eta)},1\big].
\label{eq:cbe}
\end{equation}

\paragraph{Design rationale.}
Both gaps are bounded, non-negative and vanish at equality, so
$\Psi:=\gmass+\eta\gcont=-\log B$ is bounded and vanishes exactly at
$\Uv=\Ut$; exponentiation makes $B=1$ only at equilibrium. Max-pooling ensures
duplication invariance, row-stochastic $A$ makes forces comparable across
atoms, and the \emph{additive} gaps provide a Lyapunov function for guarded
descent.

\begin{proposition}
\label{prop:cbe}
For any row-stochastic $A$, $\eta>0$ and nonzero $\Uv,\Ut\in\mathbb{R}_{+}^{N}$:
\emph{(i)} $B(\Uv,\Ut)=B(\Ut,\Uv)$;
\emph{(ii)} with $\delta=0$ in Eq.~\eqref{eq:gaps} and $0/0$ gaps defined as zero,
$B(\alpha\Uv,\alpha\Ut)=B(\Uv,\Ut)$ for every $\alpha>0$, while a fixed $\delta>0$ introduces a perturbation that vanishes as
$\delta$ becomes small relative to the denominators;
\emph{(iii)} $B$ is unchanged by duplicating any region or token;
\emph{(iv)} $B\in[e^{-(1+\eta)},1]$;
\emph{(v)} $B=1\iff\Uv=\Ut$;
\emph{(vi)} if $\|\Uv\|_1\!+\!\|\Ut\|_1<\delta_0$ the pair is reported
\textsc{low-coverage}, never balanced.
\end{proposition}

\noindent
Part~(v) separates CBE from every scalar gap we know of, which satisfy only the
forward direction. The proof is short: $\gcont\!=\!0$ forces
$\Uv\!=\!\Ut$, which forces $x^{\Vm}\!=\!x^{\Tm}$ and $c^{\Vm}\!=\!c^{\Tm}$ and
hence $\gmass\!=\!0$, independently of $A$. Part~(vi) removes the $0/0$ ambiguity
that would let empty pairs masquerade as balanced; $\delta_0=10^{-3}$ is
the low-coverage cutoff. The equivalence in (v) requires $\eta>0$.

We call a pair \emph{imbalanced} when $B(I,T)<\epsilon^\star$. The threshold
$\epsilon^\star$ maximises agreement with blind human labels on a held-out
annotation set and is never tuned on retrieval metrics, which gives
$\epsilon^\star\!=\!0.71$.

\begin{figure*}[t]
\centering
\includegraphics[width=\textwidth]{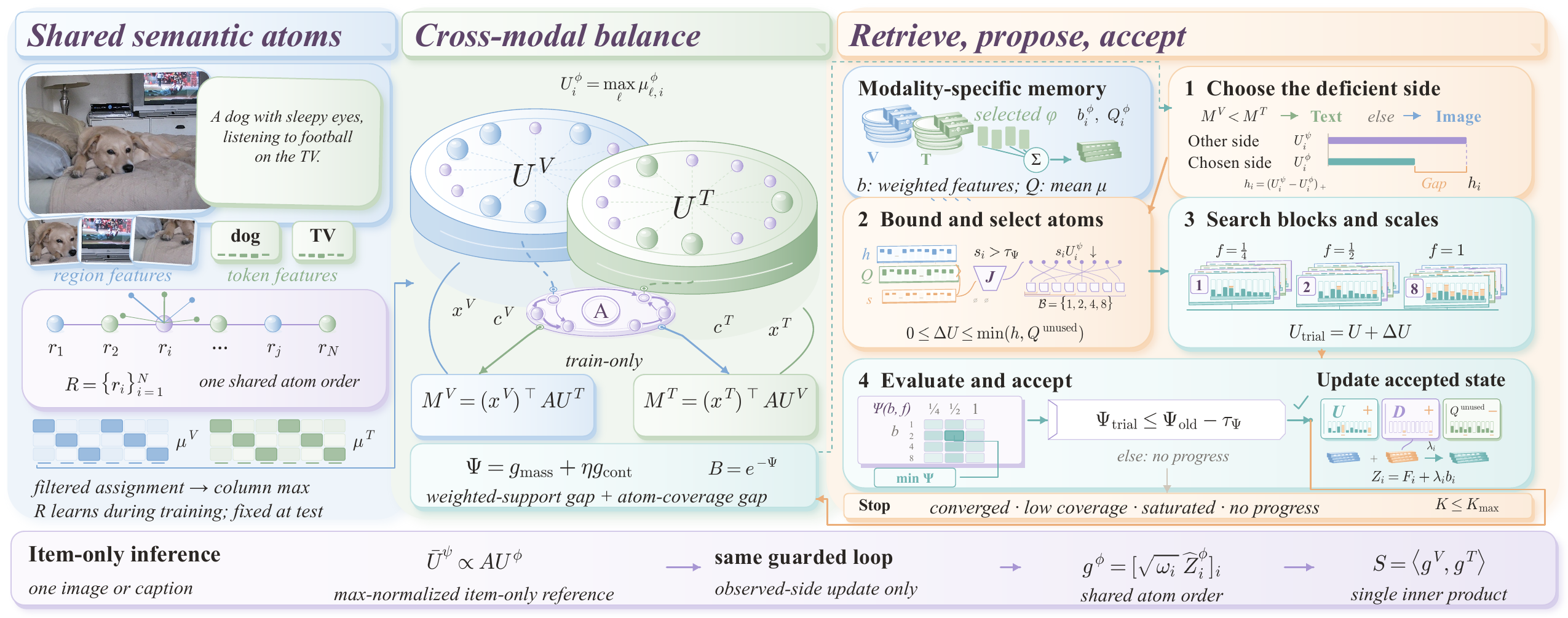}
\caption{\ours{} pipeline. The main panel uses paired profiles during training and diagnostics; the footer substitutes an item-only co-occurrence reference at inference, without reading candidates. Proposed increments are written to the observed representation only after the guard accepts them. Coverage glyphs, potential shading, and the selected trial are schematic. Index-aligned units retain cacheable, item-only embeddings and single-inner-product scoring.}
\label{fig:framework}
\end{figure*}

\section{\ours{}: Closed-Loop Supplementation}
\label{sec:method}

The estimator induces a potential
\begin{equation}
\Psi(\Uv,\Ut)=-\log B=\gmass+\eta\,\gcont\in[0,1+\eta],
\label{eq:psi}
\end{equation}
which \ours{} descends by supplementing the deficient side, with finite
termination, a potential decrease at each accepted step, and
candidate-independent evidence.

\paragraph{Which side is deficient?}
Because $M^{\phi}$ measures the support $\psi$ \emph{provides} to $\phi$'s salient
concepts, a small $\Mv$ means the \emph{text} under-covers: the deficient
modality is $\Tm$ if $\Mv<\Mt$ and $\Vm$ otherwise, not the naive opposite. Choosing wrongly leaves $\Psi$ essentially unchanged and, as
Fig.~\ref{fig:mechanism}a shows, monotonically \emph{hurts} retrieval on exactly
the deciles where the correct choice helps most, and a unit test asserts this sign.

\subsection{Bounded guarded control}
Let $Q_i$ be the evidence mass atom $i$ may legitimately supply
(\S\ref{sec:bank}); each modality has its own budget $Q^\phi$. The \emph{headroom}
(remaining coverage allowance) $h_i=(U^{\psi}_i-U^{\phi}_i)_{+}$ and the
feasible step $s_i=\min(h_i,\,Q_i^{\text{unused}})$ encode a cross-modal evidence
bound---we may raise a concept on the poor side only to the level the rich side
already certifies:
\begin{equation}
U^{\phi,\mathrm{new}}_i=U^{\phi}_i+\Delta_i,\qquad
0\le\Delta_i\le\min(h_i,Q_i^{\mathrm{unused}}).
\label{eq:cap}
\end{equation}
Algorithm~\ref{alg:bgc} searches blocks of deficient concepts and step scales,
accepting only a verified decrease of at least $\tau_\Psi$. Sub-unit scales
avoid overshooting equilibrium. We use block sizes $\mathcal{B}=\{1,2,4,8\}$,
scales $\mathcal{F}=\{0.25,0.5,1\}$ and $\tau_\Psi=10^{-3}$.
Every exit returns the final profiles, accumulated increments $D^\Vm,D^\Tm$
and indicated state.

\begin{algorithm}[t]
\caption{Bounded Guarded Controller (one pair)}
\label{alg:bgc}
\small
\begin{algorithmic}[1]
\STATE {\bfseries In:} $\Uv,\Ut,A,Q,\epsilon^\star,K_{\max},\tau_\Psi$
\STATE $D^\phi\leftarrow0$, $Q^{\phi,\mathrm{unused}}\leftarrow Q^\phi$ for both sides
\STATE {\bfseries if} $\|\Uv\|_1\!+\!\|\Ut\|_1\!<\!\delta_0$ {\bfseries ret.}
       \textsc{low-coverage}
\FOR{$k=1$ {\bfseries to} $K_{\max}$}
  \STATE $\Psi\!\leftarrow\!\gmass\!+\!\eta\gcont$;\ {\bfseries if}
         $\Psi\!\le\!-\!\log\epsilon^\star$ {\bfseries ret.} \textsc{converged}
  \STATE $\phi\leftarrow\Tm$ {\bfseries if} $\Mv\!<\!\Mt$ {\bfseries else}
         $\Vm$\hfill{\small// deficient side}
  \STATE $\mathcal{J}\!\leftarrow\!\{i:s_i\!>\!\tau_\Psi\}$,\ \
         $s_i\!=\!\min(h_i,Q_i^{\phi,\mathrm{unused}})$;\ {\bfseries if} $\mathcal{J}\!=\!\emptyset$
         {\bfseries ret.} \textsc{saturated}
  \STATE sort $\mathcal{J}$ by $s_iU^{\psi}_i$ desc.; search
         $b\in\mathcal{B}$, $b\le|\mathcal{J}|$, $f\in\mathcal{F}$ for
         $\Delta^\star=f\,s\odot\mathbb{1}_{\mathcal{J}_{1:b}}$
         minimising $\Psi(U^\phi+\Delta^\star,U^\psi)$
  \STATE {\bfseries if} $\Psi(U^\phi+\Delta^\star,U^\psi)>\Psi-\tau_\Psi$
         {\bfseries ret.} \textsc{no-progress}
  \STATE $U^{\phi}\!\mathrel{+}=\!\Delta^\star$; $D^\phi\mathrel{+}=\Delta^\star$;\
         $Q^{\phi,\mathrm{unused}}\!\mathrel{-}=\!\Delta^\star$
\ENDFOR
\STATE recompute $\Psi$; {\bfseries ret.} \textsc{converged} {\bfseries if}
       $\Psi\!\le\!-\!\log\epsilon^\star$ {\bfseries else} \textsc{max-iter}
\end{algorithmic}
\end{algorithm}

\begin{proposition}
\label{prop:bgc}
For every pair, Alg.~\ref{alg:bgc} satisfies
\emph{(i)} \textbf{feasibility}: Eq.~\eqref{eq:cap} holds at every iteration;
\emph{(ii)} \textbf{monotonicity}: every accepted step gives
$\Psi_{k+1}\le\Psi_k-\tau_\Psi$, so $B$ is non-decreasing;
\emph{(iii)} \textbf{termination}: at most
$\min\!\big(K_{\max},\lfloor(1{+}\eta)/\tau_\Psi\rfloor\big)$ accepted steps, and
one of five explicit exit states is always returned;
\emph{(iv)} \textbf{single consumption}: each unit of bank evidence is spent at
most once.
\end{proposition}

\noindent
Since $\Psi\ge0$, $\Psi_0\le1+\eta$ and each accepted step removes
$\ge\tau_\Psi$, termination follows. With $\eta\!=\!0.5,\tau_\Psi\!=\!10^{-3}$,
the potential bound is $1500$ and $K_{\max}\!=\!5$ binds first, preventing
unbounded oscillation. Across $30$K pairs (\S\ref{sec:cost}), every accepted
step reduced the potential and respected the cap.

\subsection{Conservative representation update}
Clipping a scalar without bounding its feature update can add unaccounted
representation mass. Define each atom feature by
\begin{equation*}
F_i^\phi=\widehat{\Pi_i\!\left(
\frac{\sum_\ell\mu^\phi_{\ell,i}e_\ell}
{\max(\delta,\sum_\ell\mu^\phi_{\ell,i})}\right)},
\end{equation*}
where $\Pi_i$ is a learned linear projection to $d_u=64$ dimensions; an
unassigned atom has zero feature. With $\Delta U_i=D_i^\phi$ the accumulated
accepted increment and $b_i$ the bank's evidence vector,
\begin{equation}
Z^{\phi}_i=F^{\phi}_i+\lambda_i\,b_i,\qquad
\lambda_i=\Delta U_i\big/(Q_i+\delta).
\label{eq:update}
\end{equation}

\begin{proposition}
\label{prop:cons}
$\sum_i\lambda_iQ_i=\sum_i\Delta U_i-\mathcal{O}(\delta)$, with relative error at
most $\delta/\min_{i:\Delta U_i>0}Q_i$ when the total increment is nonzero;
zero increments give exact equality.
\end{proposition}

\noindent
Measured over $30$K pairs the maximum relative conservation error is
$7.0\times10^{-6}$ in float32 arithmetic.

\subsection{Train-only evidence and candidate independence}
\label{sec:bank}
Bank entry $b_i$ is the normalised membership-weighted mean of the top-$k=12$ \emph{training} token
features with highest membership to atom $i$, and $Q_i$ their mean
membership. Modality-specific banks, dictionary and $A$ use training data
only and are frozen for inference.

At inference, the absent-side reference is computed from the item itself:
$\bar U^\psi=AU^\phi/\max(\delta,\max_i(AU^\phi)_i)$.
Algorithm~\ref{alg:bgc} uses $(U^\phi,\bar U^\psi)$, with the observed
modality's budget in both slots, and only $D^\phi$ is written back. The cap
then reflects a training co-occurrence prior, not a test partner; the guard
bounds the update but does not certify that this prior is correct for each item.

\begin{proposition}
\label{prop:indep}
$Z^{\phi}(e)$ depends only on item $e$ and the fixed trained encoder,
projections and $(R,A,\mathrm{bank},Q,\omega)$. Hence
\emph{(i)} no test-time information from any candidate enters $Z$;
\emph{(ii)} for any query, the relative order of two candidates is unaffected by
the presence of a third; \emph{(iii)} gallery embeddings are computed once and cached, and
scoring stays a single inner product.
\end{proposition}

\noindent
Part~(ii) rules out candidate-adaptive encoding; it does not guarantee that
all negative scores decrease. Empirically, pair-conditioned fusion
raises top-$K$ hard-negative similarity
by $+0.055$, nearly as much as positives ($+0.058$), whereas \ours{} raises
positives by $+0.061$ and hard negatives by just $+0.014$.

\subsection{Scoring and objective}
Because the dictionary is shared, the sides are index-aligned and the score is a
plain inner product over rebalanced units,
$S(I,T)=\sum_i\langle\hat{Z}^{\Vm}_i,\hat{Z}^{\Tm}_i\rangle\,\omega_i$, absorbed
into one $N\!\cdot\!d_u$-dimensional embedding by scaling each block by
$\sqrt{\omega_i}$, where $\omega_i=N\,\mathrm{softmax}(u)_i$ for learned
logits $u$. Training adds two terms to the hardest-negative triplet loss
and, crucially, \emph{aligns the objective with the measurement}:
\begin{equation}
\mathcal{L}=\mathcal{L}_{\mathrm{tri}}
+\alpha\,\mathbb{E}\big[\Psi(\Uv,\Ut)\big]
+\beta\,\mathcal{L}_{\mathrm{div}},
\label{eq:loss}
\end{equation}
where $\alpha=0.4$, $\beta=0.1$ and the expectation is over positive training
pairs. The triplet term averages
$[m-S(I,T)+S(I,T^-)]_+ + [m-S(I,T)+S(I^-,T)]_+$,
with hardest in-batch negatives $I^-,T^-$, margin $m=0.2$ and
$[a]_+=\max(a,0)$. The second term is exactly the potential the controller
descends at inference. With $G=\hat R\hat R^\top$, the dictionary regulariser is
\begin{equation*}
\begin{aligned}
\mathcal{L}_{\mathrm{div}}={}&\frac{\theta}{N^2}\|G-I_N\|_F^2\\
 &+\frac{1-\theta}{N}\sum_i
 \mathrm{CE}\!\left(A_{i\cdot},\mathrm{softmax}(G/\rho)_{i\cdot}\right),
\end{aligned}
\end{equation*}
where $I_N$ is the identity, $\mathrm{CE}(p,q)=-\sum_jp_j\log q_j$,
$\theta=0.4$ and $\rho=0.07$, combining dictionary orthogonality with
co-occurrence consistency.
The encoder, shared-space and atom projections, $R$ and $u$ are trained;
$A$, bank vectors and $Q$ are training statistics. Dictionary updates also use
feature moving averages. Gradients pass through $\Psi$, not the discrete
controller; frozen-backbone experiments keep the encoder fixed. The effective rank of $R$ stays at $58.7/64$, so the dictionary does not
collapse. With $P$ regions, $Q$ words and joint dimension $d$, membership costs
$\mathcal{O}((P{+}Q)Nd)$ and the controller
$\mathcal{O}(K_{\max}|\mathcal{B}||\mathcal{F}|N)$ with $N\!=\!64$, both once per
\emph{item}, retaining dual-encoder scoring.

\section{Experiments}

\subsection{Protocol}
We use Flickr30K \citep{flickr30k2014} and MSCOCO \citep{coco2014} with the
standard splits, reporting R@$1$/$5$/$10$ in both directions and rSum. To make
this a comparison of \emph{mechanisms} rather than backbones, our primary
baseline is D2S-VSE \citep{d2svse2025} \textbf{re-trained by us} on identical
BUTD region features \citep{butd2018}, text encoder \citep{bert2019}, optimiser
and schedule. Table~\ref{tab:main} compares target-split retrieval training
without web-scale image--text pretraining; it is not an absolute ranking against
large pretrained models. \ours{} adds $1.8\%$ parameters. All models use five seeds.
Reported intervals are $95\%$ cluster bootstraps over image clusters
\citep{efron1994bootstrap}, respecting the five-captions-per-image dependence,
and $p$-values come from paired permutation tests on the same clustering, with
Holm correction \citep{holm1979} over the two primary endpoints (bidirectional
mean R@$1$ on Flickr30K and MSCOCO-5K). Hyperparameters
($\epsilon^\star\!=\!0.71$, $\eta\!=\!0.5$, $\tau_f\!=\!0.10$, $N\!=\!64$,
$K_{\max}\!=\!5$) were chosen on validation data only.

\subsection{Does the estimator measure what we claim?}
\label{sec:construct}

Because the controller acts on the estimator, CBE must be validated against
evidence external to the model. Three annotators labelled $1{,}200$ Flickr30K
pairs for which side is semantically richer (three-way; Krippendorff's
$\alpha\!=\!0.71$ \citep{krippendorff2004}), seeing no model output.

\begin{figure}[t]
\centering
\includegraphics[width=\columnwidth]{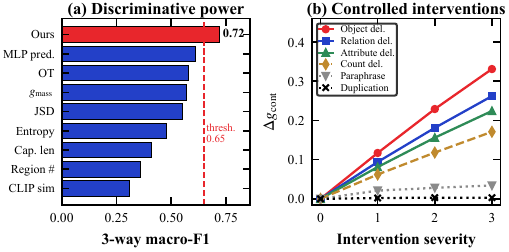}
\caption{Construct validity against \emph{blind human labels}. (a) Three-way
macro-F1 of nine candidate estimators. The dashed line is the acceptance
threshold. (b) The estimator rises monotonically with semantic deletion and
stays flat under paraphrase and duplication.}
\label{fig:construct}
\end{figure}

\paragraph{Agreement.}
CBE reaches AUROC $0.843$ and three-way macro-F1 $0.72$, clearing the
acceptance threshold of $0.65$ fixed before evaluation (Fig.~\ref{fig:construct}a).
Every surface proxy fails: caption length $0.41$, region count $0.36$, CLIP
similarity $0.31$ (chance level, so off-the-shelf similarity carries no signal
about imbalance). The $\gmass$-only variant reaches $0.57$ and an entropy gap
$0.48$, so the content term supplies most of the discriminative power. A learned
MLP predictor on the same inputs reaches $0.61$, so the \emph{structure} of
Eq.~\eqref{eq:cbe}, not capacity, does the work. An optimal-transport
discrepancy \citep{cuturi2013sinkhorn,villani2009ot} reaches $0.58$ at
$19\times$ the cost.

\paragraph{Causality, not correlation.}
Figure~\ref{fig:construct}b applies controlled interventions of increasing
severity to one side while holding the other fixed. Deleting objects, relations,
attributes and counts each raises $\gcont$ monotonically ($+0.33$, $+0.26$,
$+0.22$, $+0.17$ at severity $3$), while two null interventions leave it flat:
paraphrase, which changes surface form but not content ($+0.034$), and
duplication, which changes token counts but not coverage ($+0.003$, the empirical
face of Prop.~\ref{prop:cbe}(iii)). A statistic that responds to semantic removal
and ignores surface manipulation is measuring semantics. Calibrating
$\epsilon^\star$ on human labels alone and only then measuring prevalence gives
$45.6\%$ and $49.1\%$ against human rates of $44.2\%$ and $47.9\%$
(Fig.~\ref{fig:prevalence}), grounding the prevalence claim in evidence
external to the model.

\begin{table*}[t]
\centering
\footnotesize
\setlength{\tabcolsep}{4.1pt}
\begin{tabular}{lccccccccccccc}
\toprule
& \multicolumn{7}{c}{\textbf{Flickr30K 1K test}} & \multicolumn{6}{c}{\textbf{MSCOCO 5K test}}\\
\cmidrule(lr){2-8}\cmidrule(lr){9-14}
& \multicolumn{3}{c}{Image$\to$Text} & \multicolumn{3}{c}{Text$\to$Image} & &
  \multicolumn{3}{c}{Image$\to$Text} & \multicolumn{3}{c}{Text$\to$Image}\\
\cmidrule(lr){2-4}\cmidrule(lr){5-7}\cmidrule(lr){9-11}\cmidrule(lr){12-14}
Method & R@1 & R@5 & R@10 & R@1 & R@5 & R@10 & rSum & R@1 & R@5 & R@10 & R@1 & R@5 & R@10\\
\midrule
SGRAF \citep{sgraf2021}    & 77.8 & 94.1 & 97.4 & 58.5 & 83.0 & 88.8 & 499.6 & 57.8 & 84.9 & 91.6 & 41.9 & 70.7 & 81.3\\
VSE$\infty$ \citep{gpo2021}& 81.7 & 95.4 & 97.6 & 61.4 & 85.9 & 91.5 & 513.5 & 58.3 & 85.3 & 92.3 & 42.4 & 72.7 & 83.2\\
NAAF \citep{naaf2022}      & 81.9 & 96.1 & 98.3 & 61.0 & 85.3 & 90.6 & 513.2 & 58.9 & 85.2 & 92.0 & 42.5 & 70.9 & 81.4\\
CHAN \citep{chan2023}      & 79.7 & 94.5 & 97.3 & 60.2 & 85.3 & 90.7 & 507.7 & 59.8 & 87.2 & 93.3 & 44.9 & 74.5 & 84.2\\
CIBRN \citep{cibrn2023}    & 80.7 & 95.8 & 98.5 & 61.8 & 86.2 & 91.8 & 514.8 & 60.5 & 86.9 & 93.1 & 44.6 & 74.2 & 84.0\\
HREM \citep{hrem2023}      & 84.0 & 96.1 & 98.6 & 64.4 & 88.0 & 93.1 & 524.2 & 64.0 & 88.5 & 93.7 & 45.4 & 75.1 & 84.3\\
CORA \citep{cora2024}      & 83.7 & 96.4 & 98.4 & 65.1 & 88.3 & 93.0 & 524.9 & 63.5 & 88.1 & 93.6 & 46.8 & 75.9 & 85.1\\
LAPS \citep{laps2024}      & 85.1 & \best{97.7} & \best{99.2} & 66.9 & 89.1 & 93.5 & 531.5 & 65.3 & 88.2 & 93.6 & 47.6 & 76.1 & 85.3\\
D2S-VSE \citep{d2svse2025}\,$\dagger$ & 85.2 & 97.0 & 98.8 & 67.6 & 89.4 & 93.7 & 531.7 & 66.0 & 88.4 & 93.8 & 48.9 & 77.6 & 87.6\\
\midrule
\best{\ours{} (ours)}      & \best{86.8} & 97.6 & 99.1 & \best{69.4} & \best{90.3} & \best{94.7} & \best{537.9} & \best{68.2} & \best{89.6} & \best{94.7} & \best{50.9} & \best{79.2} & \best{88.4}\\
$\Delta$ over $\dagger$    & +1.6 & +0.6 & +0.3 & +1.8 & +0.9 & +1.0 & \best{+6.2} & +2.2 & +1.2 & +0.9 & +2.0 & +1.6 & +0.8\\
\bottomrule
\end{tabular}
\caption{Main retrieval results. $\dagger$ re-trained by us with identical region
features, text encoder, optimiser and schedule, so the mechanism is the only
difference. rSum: MSCOCO-5K $462.3\!\to\!\best{471.0}$ ($+8.7$), MSCOCO-1K
$540.5\!\to\!\best{546.6}$ ($+6.1$). Gains on both primary endpoints are
significant after Holm correction ($p<10^{-3}$, five seeds).}
\label{tab:main}
\end{table*}

\subsection{Main results}

Table~\ref{tab:main} summarises the main comparison. rSum improves by $6.2$,
$6.1$ and $8.7$ on Flickr30K, MSCOCO-1K and MSCOCO-5K over the re-trained
matched D2S-VSE baseline, and both primary endpoints remain significant after
Holm correction ($p<10^{-3}$). Among the baselines, methods that model capacity
asymmetry (CIBRN, D2S-VSE) rank highest, and \ours{} improves on them by
combining a validated estimator with a controller that carries guarantees. The
improvement concentrates at R@$1$ ($+1.6$ to $+2.2$) and narrows by R@$10$
($+0.3$ to $+1.0$), consistent with a method that corrects which candidate is
ranked first, and it grows with gallery size ($+6.1$ at 1K, $+8.7$ at 5K), where
more distractors can match an impoverished description. The five-seed standard
deviation is at most $0.63$ rSum, well below these margins.

\subsection{Generality and compositional stress}

Learning the dictionary, atom projections and scoring weights, and building
training memories on top of \emph{frozen} encoders, \ours{} lifts CLIP ViT-L/14 \citep{clip2021} on Flickr30K from
$88.1/73.4$ to $90.5/76.1$ i2t/t2i R@1 and BLIP \citep{blip2022} from
$96.6/87.2$ to $97.4/88.4$. The pattern matches the mechanism: stronger
pretraining reduces coverage imbalance without removing it, and \ours{} recovers
what remains. On SugarCrepe \citep{sugarcrepe2023}, which probes the relations
and attributes that imbalance suppresses, accuracy rises $79.4\!\to\!83.1$
($+3.7$) with no compositional supervision.

\subsection{Why it works: equal-budget controls}
\label{sec:mech}

To attribute the gain to the mechanism itself rather than to added capacity or
evidence, Table~\ref{tab:ablate}(a) compares \ours{} against six controls that
hold the budget fixed (same backbone, schedule, supplemented-unit count and
parameters within $0.4\%$) and differ only in mechanism, evaluated on the
primary statistic.

Each design choice contributes measurably.
Replacing CBE with a normalised capacity gap costs $1.35$, and replacing it with
an equal-capacity learned MLP predictor costs $1.50$, so the gain is attributable to
\emph{form}, not parameters. Replacing the closed loop with one-shot top-$K$
supplementation costs $1.14$. Replacing cross-conditioned factors with
same-source ones costs $2.44$, the largest mechanism effect and direct evidence
that the arm/force split is load-bearing. Adding the same evidence mass at
\emph{random} atoms costs $3.00$: supplementation per se does not help,
whereas supplementing where the estimator points does.

\begin{figure}[t]
\centering
\includegraphics[width=\columnwidth]{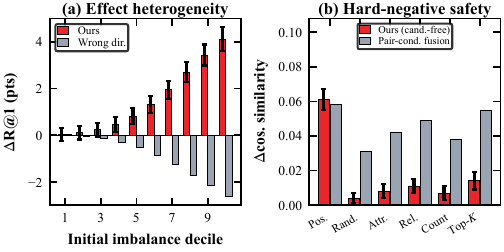}
\caption{Mechanism and safety within one trained model. (a) Effect by
initial-imbalance decile, together with the wrong-direction control. (b) \ours{}
separates positives from hard negatives by $4.4\times$, while pair-conditioned
fusion separates them by only $1.05\times$.}
\label{fig:mechanism}
\end{figure}

\paragraph{Heterogeneity by imbalance level.}
Figure~\ref{fig:mechanism}a stratifies one model's predictions by initial
imbalance decile. The effect is monotone and strongly heterogeneous: $+0.05$
points in the most balanced decile rising to $+4.12$ in the most imbalanced.
Deliberately supplementing the \emph{wrong} side reverses the pattern, reaching
$-2.62$ in that same decile, a sign flip that no capacity-based explanation
produces. At pair level, restored
balance tracks improved MRR ($\rho\!=\!0.41$), while an equal-norm control
adding the same vector magnitude without restoring balance gives
$\rho\!=\!0.03$. Balance restoration, not perturbation magnitude, is the
active ingredient.

\subsection{Do no harm, and hard-negative safety}
\label{sec:harm}

\emph{``Do not disturb my circles''}, traditionally attributed to Archimedes
\citep{dijksterhuis1987archimedes}, is the right instruction here: a mechanism
should improve imbalanced pairs while leaving balanced ones alone. Restricted to
pairs the estimator calls balanced, \ours{} leaves bidirectional R@1
statistically unchanged ($+0.04$, $p\!=\!0.92$). This follows from the design:
such pairs satisfy $\Psi\le-\log\epsilon^\star$ at iteration $1$, so
Alg.~\ref{alg:bgc} exits \textsc{converged} without touching them.

The second safety question is whether supplementation makes hard negatives easier
to confuse. Figure~\ref{fig:mechanism}b decomposes the similarity shift by
negative type: \ours{} raises positive similarity by $+0.061$ while moving
attribute, relation, count and top-$K$ hard negatives by at most $+0.014$, a
$4.4\times$ margin. Pair-conditioned fusion raises hard negatives by $+0.055$
against $+0.058$ for positives, a margin of $1.05\times$, because it enriches
whatever it is shown, including the wrong candidate.
This observed separation complements, but is not implied by,
Proposition~\ref{prop:indep}(ii).

\paragraph{Component ablation.}
Table~\ref{tab:ablate}(b) isolates individual components. Cross-conditioning is the most valuable single choice ($-8.0$ rSum,
dropping \emph{below} the backbone: a badly instantiated lever is worse than no
lever). The content term is next ($-3.3$), consistent with its dominance in the
construct analysis. Duplication-invariant pooling is worth $-2.9$: summing
memberships lets repetition masquerade as coverage, after which the controller
supplements the wrong concepts. Guarded descent and the closed loop improve accuracy ($-1.1$ and $-0.8$ when
removed) and ensure termination. The train-only bank preserves candidate
independence (Prop.~\ref{prop:indep}), enabling cached, single-pass galleries
unavailable with the in-batch variant.

\begin{table}[t]
\centering
\footnotesize
\setlength{\tabcolsep}{3.2pt}
\begin{tabular}{lcc}
\toprule
\multicolumn{3}{l}{\emph{(a) Equal-budget mechanism controls} ($\Delta$ bidir.\ R@1)}\\
Variant & $\Delta$ vs ours & 95\% CI\\
\midrule
$\to$ normalised capacity gap            & $-1.35$ & \ci{-2.13}{-0.60}\\
$\to$ learned MLP predictor              & $-1.50$ & \ci{-2.31}{-0.71}\\
$\to$ one-shot top-$K$ (no loop)         & $-1.14$ & \ci{-1.84}{-0.45}\\
$\to$ same-source lever factors          & $-2.44$ & \ci{-3.35}{-1.57}\\
$\to$ equal-mass random supplementation  & $-3.00$ & \ci{-3.99}{-2.05}\\
\emph{do no harm}: balanced subset only  & $+0.04$ & \ci{-0.54}{0.62}\\
\midrule
\multicolumn{3}{l}{\emph{(b) Component ablation} (rSum, Flickr30K)}\\
Configuration & rSum & $\Delta$\\
\midrule
\best{\ours{} (full)}                            & \best{537.9} & --\\
w/o cross-conditioning (same-source)             & 529.9 & $-8.0$\\
w/o content gap $\gcont$ ($\eta\!=\!0$)          & 534.6 & $-3.3$\\
w/o duplication-invariant pooling (sum)          & 535.0 & $-2.9$\\
w/o train-only bank (in-batch)$^\ast$            & 536.3 & $-1.6$\\
w/o guarded descent ($\tau_\Psi\!=\!0$)          & 536.8 & $-1.1$\\
w/o closed loop ($K_{\max}\!=\!1$)               & 537.1 & $-0.8$\\
backbone only (no \ours{})                       & 531.7 & $-6.2$\\
\bottomrule
\end{tabular}
\caption{Ablations. (a) Controls at equal parameter, FLOP and evidence budget.
(b) One component removed at a time. $^\ast$violates Prop.~\ref{prop:indep};
reported for completeness only.}
\label{tab:ablate}
\end{table}

\subsection{Controller behaviour, cost and robustness}
\label{sec:cost}

\paragraph{Controller behaviour.}
Across $30$K paired-profile diagnostics, exits are \textsc{converged} $97.81\%$,
\textsc{saturated} $1.21\%$, \textsc{no-progress} $0.97\%$ and \textsc{max-iter}
$0.003\%$. Mean iterations are $0.80$ (p$99\!=\!1$), and mean balance rises
from $0.646$ to $0.817$. All trajectories obey
Propositions~\ref{prop:bgc}--\ref{prop:cons}: accepted steps reduce the potential,
respect Eq.~\eqref{eq:cap} and never reuse evidence; maximum relative
conservation error is $7.0\times10^{-6}$. Mean headroom utilisation is
$11.5\%$, well within the feasible region.

\paragraph{Cost.}
Candidate-independent gallery embeddings are cached. At a $100$K gallery,
p$95$ query latency is
$46.1$\,ms against $43.5$\,ms for the plain dual encoder ($1.06\times$) and
$3921$\,ms for pair-conditioned fusion ($85\times$ ours). Training adds $14\%$
wall-clock.

\paragraph{Robustness.}
In a corruption study, \ours{} delivers its largest gains
precisely where coverage is damaged: $+6.42$ against $+2.11$ for the strongest
baseline under semantic missingness, and $+4.87$ against $+1.62$ under region
masking. Gains taper for coverage-preserving corruptions, consistent with the
mechanism's scope.

\begin{figure}[t]
\centering
\includegraphics[width=0.88\columnwidth]{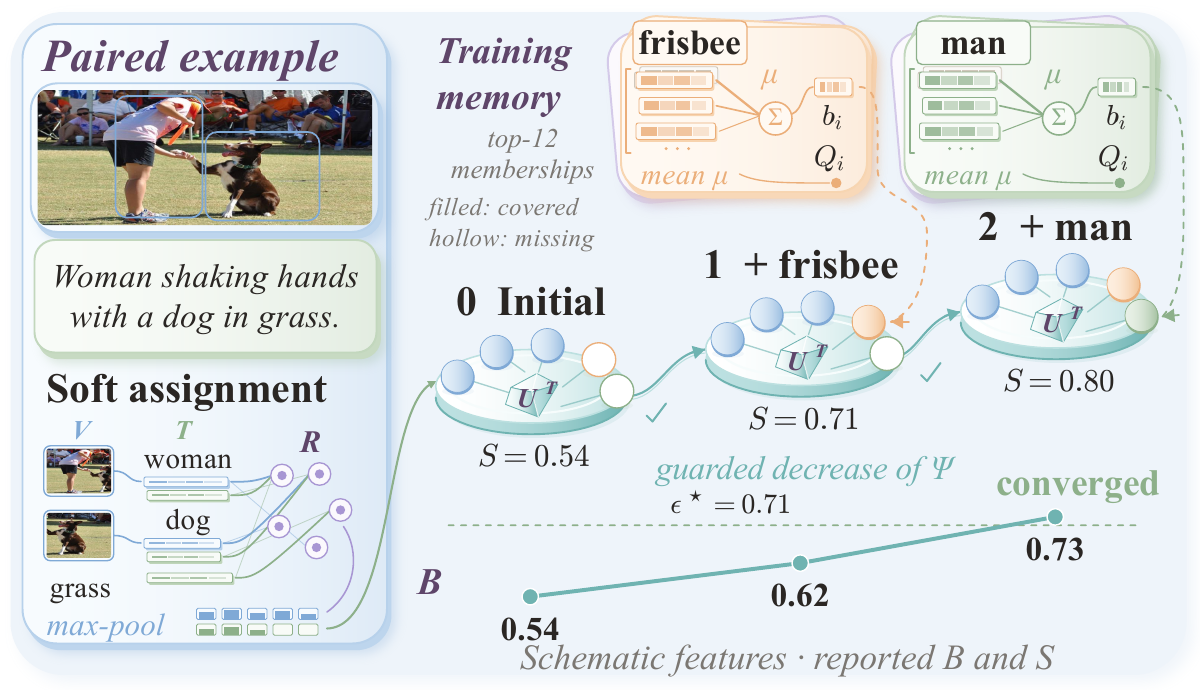}
\caption{Paired-profile diagnostic: accepted text increments add \emph{frisbee}, then \emph{man}. Balance $0.54\!\to\!0.62\!\to\!0.73$ crosses $\epsilon^\star=0.71$; true-pair similarity rises $0.54\!\to\!0.71\!\to\!0.80$. Deployment uses the item-only reference (\S\ref{sec:bank}).}
\label{fig:case}
\end{figure}

\section{Scope and Future Directions}

\ours{} addresses pairs whose descriptions are correct but unequally complete,
and its guarantees concern coverage profiles on the shared dictionary. Combining
coverage control with correspondence denoising \citep{cream2024,l2rm2024} would
carry the mechanism to pairs whose descriptions disagree, and enriching the
evidence bank beyond the training corpus would widen the concept space the
controller can certify. All results use the single Flickr30K-calibrated threshold
$\epsilon^\star=0.71$; an independent calibration on MSCOCO lands at $0.73$,
so one calibration serves a broad natural-image domain.

\section{Conclusion}

This work develops coverage imbalance from an informal intuition into a measured
quantity and then into one that can be actively controlled. The Coverage--Balance
Estimator quantifies imbalance with properties established by proof and validated
against blind human judgement, and \ours{} corrects it in a closed loop with
guaranteed termination, conservation and candidate independence. The improvements
hold across three splits, two frozen backbones and a compositionality benchmark,
concentrate on the imbalanced pairs the method targets, and are obtained at
dual-encoder inference cost.

\FloatBarrier
\nocite{liu2023interpretable,liu2022efficient,liu2022explainable}
\bibliography{refs}

\end{document}